\documentclass[a4paper,twoside]{article}

\usepackage{epsfig}
\usepackage{subcaption}
\usepackage{calc}
\usepackage{amssymb}
\usepackage{amstext}
\usepackage{amsmath}
\usepackage{amsthm}
\usepackage{multicol}
\usepackage{pslatex}
\usepackage{apalike}
\usepackage{algorithm2e}
\usepackage[bottom]{footmisc}
\usepackage{url}
\usepackage{hyperref}
\usepackage{booktabs}
\usepackage{tikz}
\usetikzlibrary{positioning,shapes}
\tikzset{
    >=latex,
    system/.style={
        draw,
        rounded corners=2pt,
        minimum width=3cm,
        minimum height=1.2cm,
        align=center
    },
    data/.style={
        draw,
        ellipse,
        minimum width=2cm,
        minimum height=1.2cm,
        align=center
    }
}

\usepackage{SCITEPRESS}

\begin{document}

\title{Pretraining-free End-to-End Blind Guitar Effect Cloning via Hyper-Networks}

\author{\authorname{Reemt Hinrichs\sup{1}, Lando  Rossol\sup{1}, Alexander Lange\sup{1} and Jörn Ostermann\sup{1}}
\affiliation{\sup{1}Institut für Informationsverarbeitung, Leibniz Universität Hannover, Hannover, Germany}
\email{hinrichs@tnt.uni-hannover.de}
}

\keywords{ Hyper-Network, FiLM, Blind Effect Cloning, Guitar Effects, Guitar Effect Extraction.}

\abstract{Guitar effects shape the sound of electric guitars and have played an important role in many genres of popular music. Automatically replicating such effects from reference audio could support creative music production. This work proposes hyper-networks for blind cloning of guitar effects from a reference guitar recording. The method extracts effect embeddings from a reference recording and uses them to steer neural audio-effect generators. The model components are trained jointly end-to-end without pretraining. The approach was tested with three guitar effects, namely Reverb, Delay and Distortion, and evaluated using several state-of-the-art metrics across multiple datasets as well as self-recorded guitar samples. Objective evaluations showed a superiority of hyper-conditioning over feature-wise linear modulation (FiLM). 
 A listening test with 10 subjects showed no significant difference between  the hyper-cloned guitar effects and the reference effects with a mean rating of 92.4 for the ground-truth reference effect, 91.9 for an effect-specific static neural generator, 90.3 for the hyper-conditioned and 87.5 for the FiLM-conditioned generator. }

\onecolumn \maketitle \normalsize \setcounter{footnote}{0} \vfill


\section{\uppercase{Introduction}}
\label{sec:intro}
Guitar effects are an ubiquitous tool in amateur and professional music creation. 
Many different classes of guitar effects have been developed
and become part of the "standard toolbox" of music creation, such as the well known Distortion, Delay or Phaser effects \cite{Zoelzer2011DAFXDA}. Every effect class has a huge and still rising number of different implementations developed by the musical community, each aiming to sound slightly different. In general, the impact of a guitar effect on the raw sound of a guitar is not only determined by the effect class/implementation but also the settings of its parameters of which usually at least one exists, often three or more.
It is common to sequentially combine guitar effects, yielding a so-called effect chain.

Given a musical piece, automatic extraction of the utilized guitar effect and its parameter settings can be of interest for musicians in their creative process or for producers to quickly copy a certain feeling of a piece \cite{Juergens20}. 
There are at least two approaches to  this problem of guitar effect extraction:
i) a classifier is trained on a predefined set of guitar effects with either parameter regression included or as an an additional, subsequent step by a separate model, or, ii) methods that aim to construct a signal processing chain replicating the target guitar effect (chain), be it as a black-, gray- or white-box.

\subsection{Related Work}
Work in this area, arising alongside the general machine learning/deep learning advancements starting in the 2010s, was pioneered by Stein et al. \cite{Stein10a,Stein10b} who used a Support Vector Machine and a large number of audio features to automatically determine the effect class from guitar and bass recordings. Following their approach, Schmitt and Schuller \cite{Schmitt17} investigated which acoustic features (and functionals) were relevant for the recognition of guitar effects.
This line of work was supplemented by Jürgens et al. \cite{Juergens20}, who were the first to tackle the problem of parameter setting extraction, which is necessary to fully describe a given guitar effect.
For the extraction of both, effect class and parameter settings, Comunità et al. \cite{Comunita21} proposed a two-stage approach based on Convolutional Neural Networks.
Following their approach, Hinrichs et al. \cite{Hinrichs22a,Hinrichs22b} extended this work to effect extraction from instrument mixes and effect chains.
Similarly, Guo et al. \cite{Guo2023} investigated ResNets for the problem of guitar effect chain classification.

These, and related, publications used approach i) to solve the problem of guitar effect extraction.
With the rise of deep neural networks and novel training techniques, method ii) gained more attention in recent years.

In the case of sufficient input/output pairs, neural amplifier and effect modeling techniques can be used, which are closely related to the area of virtual analog modeling, where digital signal processing, classical or neurally, is supposed to replicate the sound of analog circuits. Examples are, e.g., Ramírez et al. \cite{martinez_ramirez_deep_2020}, Steinmetz et al. \cite{steinmetz_efficient_2022} or Wright et al. \cite{wright2020neural}, where neural networks were used to learn digital audio effects or analog dynamic range compression.

In general though, only a wet target signal is available, such that no input/output training data is accessible to train a neural network or some form of differentiable digital signal processing. In particular, no larger number of input/output samples can be used to train such a model.

This particular case, where only a processed target signal is available, is referred to as blind.
Most recent works focus in particular on blind guitar effect extraction. 
Examples are Hinrichs et al. \cite{Hinrichs24} who used neural audio effect removal followed by neural effect modeling to first construct an approximately dry target signal based on which a guitar effect model is trained.
However, to obtain a sufficiently good effect approximation, a considerable length of a target signal had to be used, making it impractical for typical pop/rock music.
Moliner et al. \cite{Moliner25} used diffusion models and adversarial training to transfer guitar effects from a target to an input signal. Chen et al., in two separate works \cite{Chen24,Chen24a}, investigated one-to-many amplifier modeling by leveraging tone embeddings that were used to condition a generator model. In \cite{Chen24a}, they employ a two-step training to separately train a tone embedding network and a separate generator, conditioned via FiLM. In \cite{Chen24}, Chen et al. use mixes of clean and wet input signals to extract tone embeddings to condition a gated-convolutional neural network via a hyper-network.
Yeh et al. \cite{hyper-rnn} proposed utilizing hyper-networks to adapt a recurrent neural network in the context of black-box audio effect modeling. In their work, they evaluated data of processed signals with ground truth parameter settings that were transformed into model-weights by the hyper-network.
Finally and most recently, Long et al. \cite{TAPE} presented TAPE, an approach to learn general audio effect representations, i.e., effect embeddings. In their two step approach, an encoder (a Conformer) is first trained via a classification task using coarse effect class assignments, without taking the acoustic impact of different parameter settings into account.  Then, in another step, a small temporal convolutional neural network, FiLM-conditioned by the effect embeddings and used for the sole purpose of colorization, is trained using the output of the frozen remaining network. 

\subsection{\uppercase{Contribution}}
Previous work relied on dedicated pretraining steps of effect encoder models, usually trained by some sort of classification task. This has at least two downsides: 1) The encoder is not encouraged to meaningfully consider the impact of parameter settings and 2) in case of effect chains with multiple effects connected in a sequence, distinct chains with highly similar acoustic properties, are not encouraged to be represented similarly.

In this work, we present an end-to-end architecture and training for the problem of blind guitar effect cloning that does not require any kind of pretraining. From four seconds of a wet reference signal, effect embeddings are generated by a ResNet embedding network and turned into generator weights by a simple one-layer hyper-neural network.
The embedding, hyper- and generator networks are trained jointly, solely relying on the $L_1$+MR-STFT loss based on the generated output signal and the dry input signal of the generator that is processed by the ground truth guitar effect (yielding the target signal). This way, the impact of the parameter settings has to be naturally considered by the effect embedding network.
The same overall model is trained to be able to copy Delay, Reverb and Distortion effects.  The generation of the generator's weights by a hyper-network is compared to FiLM conditioning. This in-depth comparison yields a secondary contribution of this work. Fig. \ref{fig:full_model}  depicts the investigated approach.

Objective evaluations of the model performance are based on the $L_1$, MR-STFT loss as well as CLAP embeddings distances (among others) and estimates from separately trained classifier and parameter extraction networks. The latter yields an easily interpretable metric.
A listening test with ten subjects was also performed to assess the subjective quality and differences of the proposed approach.

A  thorough comparison to recent, highly related works \cite{TAPE,hyper-rnn,Chen24a,Chen24} is given in Section \ref{ssec:comparison_to_other_work}.

\section{\uppercase{Fundamentals}}
\label{fundamentals}

\subsection{\uppercase{Problem Description}}
Given a reference wet signal $y_{eff}$ that was created from a dry guitar signal $y_{dry}$ by the application of an  guitar effect chain, that is, $y_{eff} = f(y_{dry})$. $f$ models the combined impact of all sequentially applied guitar effects. The problem of blind guitar effect cloning is to construct an estimate $\hat{x}_{eff}$ of $x_{eff}:= f(x_{dry})$ with access to only $y_{eff}$. $x_{dry}$ is a dry guitar signal that in practice is supplied by, e.g., a musician playing their own guitar.
\begin{figure}
    \centering
    \resizebox{\linewidth}{!}{
    \begin{tikzpicture}
    \input{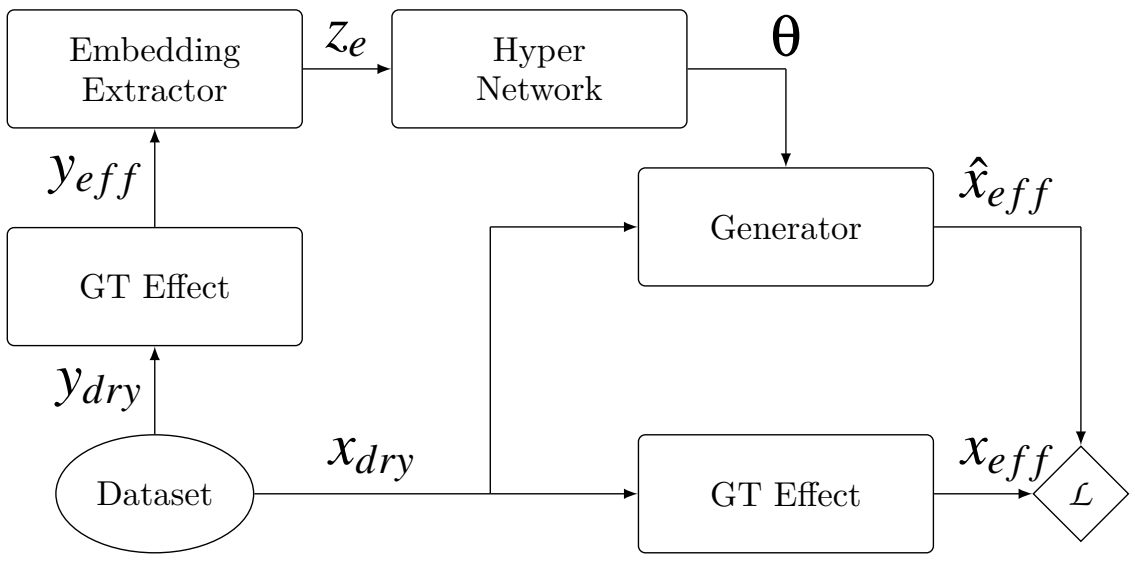}
    \end{tikzpicture}}
    \caption{End-to-End Training and inference architecture (inference without the loss and additional ground truth (GT) effect). 
    }
    \label{fig:full_model}
\end{figure}
Solutions to this problem can either attempt to compute $\hat{x}_{eff}$ directly without an explicit estimation $\hat{f}$ of $f$, or they first compute $\hat{f}$ to then obtain $\hat{x}_{eff}$ as $\hat{x}_{eff}\equiv \hat{f}(x_{dry})$.
We pursue the latter case in this work and, given a metric of interest $d$,
we aim to find an $\hat{f}$ with minimal $d(f(x_{dry}), \hat{f}(x_{dry}))$.

\subsubsection{Proposed Solution}

In \cite{Guo2023} it was shown that ResNets achieve high performance in guitar effect recognition across 13 different effect classes. Additionally, neural audio effect generator models like temporal convolutional networks, gated convolution networks or state space models achieve high quality in the modeling of certain guitar effects \cite{dbb_gb_modeling}. Finally, feed-forward networks, by the universal approximation theorem, can learn any continuous function on compact sets. As, for a fixed effect (at least for certain effects) and parameter settings, there is a weight configuration of a neural generator replicating the sound of this particular effect setting with high accuracy, thus one would expect the existence of a correspondence between ResNet embeddings and generator weights.
Accordingly, it is natural to approach the problem of blind guitar effect cloning in the following way:
A ResNet is processing the  wet reference signal $y_{eff}$ to be cloned. Its embeddings are fed to a feedforward network whose output then is directly used as generator weights.
With this configuration it is possible to train each component, in a single phase, end-to-end.
The output of the generator, $\hat{x}_{eff} = \hat{f}(x_{dry})$, is compared to the target signal, $x_{eff}= f(x_{dry})$, where $f$ is known during training.
This approach is shown in Fig. \ref{fig:full_model}.

\begin{table*}[htbp]
    \centering
    \caption{Description of the datasets used for training. The descriptions covers the subset used in our work, i.e., after screening to exclude, e.g., single note samples.}
    \label{tab:datasets}
    \resizebox{\linewidth}{!}{
    \begin{tabular}{lll}
        \toprule
        Dataset & Description & Length used \\
        \midrule
        EGDB \cite{EGDB} &Single guitar and player, multiple Genres  & 1.79 h \\
        five-guitar \cite{FiveGuitar} &Five guitars, one player, parts from six famous songs& 0.78 h\\
        GOAT \cite{GOAT} & Four guitars and players, parts from famous songs & 5.98 h\\
        GuitarJam \cite{GuitarJam}&Single guitar and player, monophonic Lead Improvisations& 2.51 h\\
        Guitar-TECHS \cite{GuitarTechs} & One guitar, one player, musical excerpts   & 0.13 h\\
        IMDT-SMT-Guitar \cite{IDMT} & Three guitars, eight genres, multiple tempi& 2.34 h\\
        Valterri \cite{Valtteri} &Two seven string guitars and one player & 2.01 h\\
        \bottomrule
    \end{tabular}}
    \label{tab:datasets}
    %
\end{table*}

\subsection{\uppercase{Methods}}
Precisely, the generator conditioning works in the following way:
From a reference audio $y_{eff}$, whose guitar effect is to be copied, a ResNet $R$, based on some time-frequency features, is extracting embedding vectors $R(y_{eff}) =:z_e\in \mathbb{R}^d$. A feedforward network $M_H$, acting as a hyper-network, is mapping these embeddings onto generator weights $\theta$, that is, $\theta = M_H(z_e)$. 
Then, given a dry input signal $x_{dry}$ to be endowed with the guitar effect of $y_{eff}$, the corresponding wet signal estimate is obtained via
\begin{equation*}
    \hat{x}_{eff} = G_{\theta}(x_{dry})
\end{equation*}
where $G_{\theta}$ is the effect generator model with weights $\theta$.
For training, each $y_{eff}$ has a known corresponding guitar effect (chain) $H_{eff}$ associated with it, i.e., $y_{eff} = H_{eff}(y_{dry})$, where $y_{dry}$ is the dry input signal that is used to obtain the wet reference signal $y_{eff}$ by application of $H_{eff}$.
Using this $H_{eff}$, the ground truth target is computed as $x_{eff} = H_{eff}(x_{dry})$. This way we can now compute a training objective using a loss $\mathcal{L}$ as 
\begin{equation*}
    \mathcal{L}(x_{eff}, G_{M_H(R(y_{eff}))}(x_{dry})).
\end{equation*}
This allows to train $R$ and $M_H$ end-to-end without pretraining, taking into account any effect particularities like parameter settings. The generator itself has no independent weights and is completely determined by the output of $M_H$. 

While the main focus of this work was to investigate the performance of this hyper-conditioned generator, a slightly different method to condition a generator, expected to be less powerful than the hyper-network method, is to use feature-wise linear modulation (FiLM) \cite{FILM} where an affine mapping is used to manipulate intermediate network features. The toolbox used for the generator model, NablaFX \cite{nablafx}, includes an optional FiLM conditioning block which, if used, is applied in every block right before the tanh activation. In this case, the embeddings extracted by the ResNet are immediately fed to each FiLM block of the generator, where NablaFX's default settings were used, which apply a three-layer multi-layer perceptron (MLP) to the input of the FiLM blocks.

\subsection{Datasets}
In total, seven distinct, publicly available datasets were used to train the proposed model.
The list of datasets is given in Table \ref{tab:datasets}. Only the electric guitar signals were considered.

As it was desirable to use training material with more realistic musical content, the datasets where pre-screened and, e.g., samples with single notes/chords removed/not considered, resulting in the specified lengths in the table. The Guitar-TECHS dataset contained a large number of excluded samples, which explains the comparatively short duration in contrast to the raw dataset duration of more than 5 hours. Only a single player provided musical excerpts in that dataset. 
For all datasets, the data was resampled to 16 kHz.

\begin{table*}
    \centering
    \caption{An overview of the guitar effects used in this work and the parameter range of each parameter of the effects. In the training, parameter settings were uniformly random sampled from the specified value range.  For the Delay effect, where the ResNet was unable to achieve a higher time resolution, a discrete set of values as specified was used in randomly sampled.}
    \resizebox{\linewidth}{!}{
    \renewcommand{\arraystretch}{1.3}
    \begin{tabular}{cc|cc|cc|cc|c|cc|cc}
        \hline
        \multicolumn{2}{c|}{Distortion} &
        \multicolumn{6}{c|}{Reverb} &
        \multicolumn{5}{c}{Delay} \\
        \hline
        \multicolumn{2}{c|}{gain (dB)} &
        \multicolumn{2}{c|}{room\_size} &
        \multicolumn{2}{c|}{wet\_level} &
        \multicolumn{2}{c|}{damping} &
        delay\_seconds &
        \multicolumn{2}{c|}{feedback} &
        \multicolumn{2}{c}{mix} \\
        \hline
        Min. & Max. &
        Min. & Max. &
        Min. & Max. &
        Min. & Max. &
        Values &
        Min. & Max. &
        Min. & Max. \\
        \hline
        8 & 35 &
        0.1 & 0.9 &
        0.15 & 0.9 &
        0.1 & 0.9 &
        $\{0.1, 0.2, \ldots, 0.9\}$ &
        0.1 & 0.4 &
        0.15 & 0.5 \\
        \hline
    \end{tabular}}
    \label{tab:audio_effect_parameters}
\end{table*}

\subsection{Model Specifications}
Due to page constraints, results for only a single model configuration can be reported. This configuration used a ResNet-18 with log-Mel spectrograms with a window size of 1024, a hop size of 256 and 128 channels as input features.
The latent dimension $d$ was set to 40. The hyper-network was a single linear layer. The TCN generator network, taken from the NablaFX toolbox \cite{nablafx}, consisted of 10 blocks, a dilation growth of 3, 32 channels and a kernel size of 3. Additionally, the direct path and skip connection flags were set to true. In all cases, tanh activations were used with an additional projection layer at the end with a linear activation. The latter was necessary\footnote{Another common solution is to leave head-room in the input data to maintain tanh-activations.} as for certain effects the maximum amplitude of $|y_{ref}|$ exceeded a value of 1. 
For the FiLM conditioned network, the ResNet Embeddings were fed to each FiLM layer via a three-layer MLP (NablaFX default).
The TCN had 28,098 parameters in all cases, the hyper-network 1,152,018, and the FiLM conditioning 24,544.

Beyond the reported results, alternative input features like complex short-time Fourier Transforms and multi-resolution log-Mel spectrograms were tested. Additionally, larger ResNets and different latent dimensions $d\in\{4,10,40,100\}$ were assessed and a more powerful hyper-network with more layers was investigated. Larger ResNets yielded slightly poorer results and the impact of the latent dimension $d$ was little beyond $d=10$. Other input features did not yield better objective performance.

\subsection{Effects}
Three distinct guitar effects were used in this work, namely, Distortion, Reverb and Feedback Delay,  all implemented via the Pedalboard library \cite{PEDALBOARD}.
Each effect comes with at least one parameter and during the training the parameter settings were randomly sampled using a uniform distribution. The considered value ranges of each effect parameter as listed in Table \ref{tab:audio_effect_parameters}.
For the Feedback Delay, in a prior regression test, it turned out that the ResNet could only achieve high parameter extraction accuracy for a rather coarse grid for the delay\_seconds parameter\footnote{\cite{Yeh26} also reported difficulties in replicating Delay effects.}, i.e., the duration in seconds between the onset of a sound and the first delayed copy. That is why for this particular parameter we restricted the value range to a discrete grid ranging from 0.1\,s to 0.9\,s in steps of 0.1\,s. Further investigations showed that the ResNet's accuracy can be considerably improved for this particular parameter by supplying additional information about the autocorrelation. 

\subsection{Training}
The training used 80\,\% of the data of each dataset listed in Table \ref{tab:datasets} for training and 20\,\% for validation. The validation split did only affect the training through the utilized plateau scheduler who monitored the progress of the validation loss. No architectural decisions were based on the validation loss. The initial learning rate was $0.001$ and decayed over the training using a plateau scheduler with a patience of 25 and a decay of 0.8. Training ended when a learn rate of $5e^{-7}$ was reached.
The loss $\mathcal{L}$ used in all trainings was 
\begin{equation*}
    \mathcal{L} = L_1 + 0.2 \cdot \text{MR-STFT},
\end{equation*}
\text{MR-STFT} taken from the auraloss toolbox \cite{auraloss}. The factor of 0.2 for the MR-STFT was inspired by \cite{dbb_gb_modeling} and the observed magnitude of the MR-STFT loss, at least initially, being on average around 4-6 times higher than the corresponding $L_1$ loss.

Each epoch consisted of ten thousand randomly selected audio segments with a batch size of 32. Each batch contained randomly selected effects and parameter settings.
 If a segment contained silence, where silence was defined as being 90\,\% of the entire segment's duration below 5\,\% of the maximum amplitude, another segment was sampled. 

In each iteration, the sampled signals for the reference signal to be copied were distinct from the samples supposed to be endowed with a guitar effect. In general, they stemmed from different guitars, players etc. This was expected to assist the ResNet to learn the task of extracting effect descriptors without regard for the musical content (e.g. timbre information).

No further augmentation like random equalization was used. All samples were peak normalized before applying the guitar effects.

\subsection{Evaluation}

The proposed approach was evaluated objectively and through a listening test. 

\subsubsection{Objective Evaluation}
The following metrics were used to objectively assess the investigated models' performances:
$\text{L}_1$, $\text{MR-STFT}$, Mel-Frequency Cepstral Coefficient (MFCC) distance, $\text{CLAP-Distance}$, $\text{Fx-Encoder++}$-distance as well as classification $\text{accuracy}$ and mean parameter regression error. 
The first four are well described in \cite{CLAPREF} and used in the same way.

The Fx-Encoder++-distance uses the recently proposed Fx-Encoder++ \cite{fxencoder}, a model for the extraction of audio effect embeddings from instrument mixes trained on many different audio effects including the classes used in this work.
The sampling rate was adjusted for the Fx-Encoder++ and CLAP evaluation to 44.1 kHz and 48 kHz, respectively.
As the interpretation of these distances is difficult, for a more interpretable distance, we separately trained ResNets  for effect classification and parameter regression. For the parameter regression, the regression ResNets extracted estimates of the parameter settings $p$ and $\hat{p}$ from wet target signals $x_{eff}$ and from $
\hat{x}_{eff}$, respectively. 
The $L_1$-distance $L_1(p,\hat{p})$ was then used as the regression distance. 
\begin{table*}[]
    \centering
    \caption{Summary of the seven test conditions of the MUSHRA including the hidden reference condition.}
    \resizebox{\linewidth}{!}{
    \begin{tabular}{c|c}
        Condition Label & Description \\\toprule
        \textbf{REF} &  Hidden reference signal\\\hline
        \textbf{ANCHOR I}  & Dry guitar sample  \\ \hline
        \textbf{ANCHOR II} & Early checkpoint of an effect specific (class + settings) TCN\\ \hline
        \textbf{ANCHOR III} & The ground truth guitar effect with substantially different parameter settings\\ \hline
        \textbf{STATIC} & A fully trained TCN optimized for a specific guitar effect including its settings (no conditioning) \\ \hline
        \textbf{HYPER} & The hyper-conditioned TCN \\ \hline
        \textbf{FILM} & The FiLM-conditioned TCN 
    \end{tabular}}
    \label{tab:conditions_summary}
\end{table*}

\subsubsection{Listening Test}
Ten subjects, all 20-28 year old students, were invited to subjectively assess the quality of the cloned guitar effects. For this purpose, a Multi-Stimulus Test with Hidden Reference and Anchor (MUSHRA) was performed where each subject was presented a reference signal, that is a dry guitar signal processed with a ground truth guitar effect, as well as several hidden signals, three of these anchor signals, where they had to rate the acoustic similarity of the hidden signals with the respective reference signal. A value of 100 indicates no difference and a value 0 indicates maximum difference.
The test was performed double blind, that is, neither the experiment conductor nor the subjects had knowledge of the ground truth test conditions. Each subject performed the MUSHRA alone in a dedicated office room using headphones connected to an audio interface. The MUSHRA was performed using the WebMUSHRA interface \cite{MUSHRASOFTWARE}.
Three guitar effects were considered in the listening test: Distortion, Reverb and Feedback Delay.

\textbf{Conditions}: In total, seven conditions including the hidden reference signal were used.
The hidden reference condition was labeled \textbf{REF}.
Three of these seven conditions were anchor signals supposed to represent a more or less stark difference to the \textbf{REF} condition, where the idea was to enable subjects to more easily grasp minor differences between conditions. This additionally allows to demonstrate different kinds of possible acoustic impairments.
The first anchor, labeled \textbf{ANCHOR I}, was the dry reference signal, that is, the very same dry guitar sample without any effect processing. The second anchor, labeled \textbf{ANCHOR II}, was a signal generated by a TCN specifically trained for the respective guitar effect and setting  but where an early checkpoint was used so that the achieved effect quality was intentionally diminished. The third anchor, labeled \textbf{ANCHOR III}, was the ground truth guitar effect but with substantially different parameter settings.
The three other test conditions consisted of i) another TCN that was specifically trained for the respective guitar effect and setting (no conditioning) but using the best model checkpoint across its training. This condition was labeled \textbf{STATIC}. ii) The hyper-conditioned TCN, labeled \textbf{HYPER}, and iii) a TCN conditioned via FiLM where the FiLM input was the output of the ResNet. This last condition was labeled \textbf{FILM}. These conditions are summarized in Table \ref{tab:conditions_summary}.

\textbf{Stimuli}: In the listening test, a major aim was to test the trained models capability to copy guitar effects from out-of-distribution guitar samples. For this purpose, two previously unseen guitars were used by two previously unrecorded players - one of the authors as well as a friend of theirs - recorded electric guitar samples using their respective, own audio interface. These samples were recorded via direct input.
One guitar was a Stratocaster Squier affinity recorded using the neck position single coil pickup and the other was a self-build Stratocaster-like electric guitar recorded with bridge-position Humbucker.
The recordings from which the dry guitar samples were extracted for the listening test were crafted to suit the respective guitar effect allowing to more easily identify the respective guitar effect and the fine-grained impact on the guitar signals. 



\begin{table}[b]
    \centering
    \caption{Effect parameters for the three settings per effect used in the MUSHRA.}
    \label{tab:effect_parameters}
    \resizebox{\linewidth}{!}{
    \begin{tabular}{c|c|ccc|ccc}
        \hline
        \textbf{Setting}
        & \multicolumn{1}{c|}{Distortion}
        & \multicolumn{3}{c|}{Delay}
        & \multicolumn{3}{c}{Reverb} \\
        & Drive (dB)
        & Delay (s) & Mix & Feedback
        & Room Size & Damping & Wet Level \\
        \hline
        1 & 12.73 & 0.9 & 0.24 & 0.11 & 0.75 & 0.71 & 0.76 \\
        2 & 17.03 & 0.5 & 0.15 & 0.18 & 0.86 & 0.64 & 0.78 \\
        3 & 24.44 & 0.3 & 0.18 & 0.32 & 0.54 & 0.72 & 0.16 \\
        \hline
    \end{tabular}}
\end{table}


\begin{figure*}[t]
  \centering
  \includegraphics[width=\textwidth]{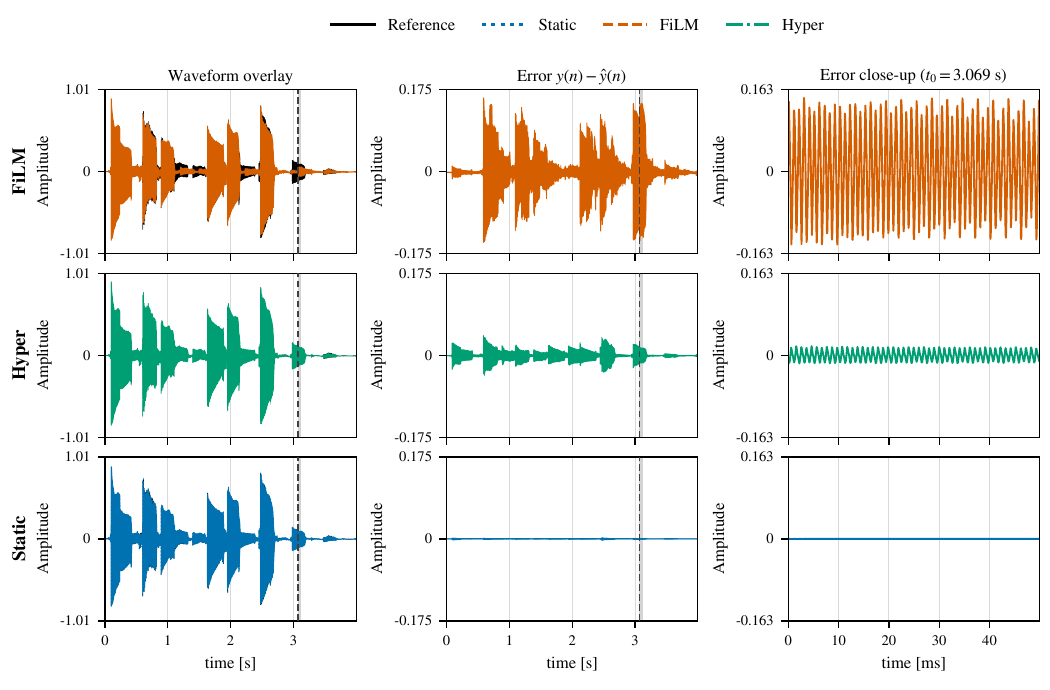}
  \caption{Waveform comparison for the delay effect between the reference and the clones obtained with FiLM conditioning (top), the hyper-network (middle) and the static model (bottom).
  Left: overlay of reference and clone.
  Middle: error $y(n)-\hat{y}(n)$ over time.
  Right: 50\,ms close-up of the error (800 samples, starting at $t_0 = 3.069$\,s, marked by the dashed line and gray bar on the left and in the middle), chosen where the mean squared errors of FiLM and Hyper differ most.
  }
  \label{fig:example_waveform}
\end{figure*}
Both guitars were alternatively used as dry input signal $x_{dry}$ of the generators and as dry input $y_{dry}$ of the reference guitar effect, the latter yielding the reference wet signal $y_{eff}$.
That way not only had the trained models never seen these guitar samples during training but there was also no systematic difference between the samples from which the effects were cloned and the samples processed by the generators.

For each guitar effect  -- Distortion, Reverb and Feedback Delay --, three different, randomly sampled parameter settings were chosen (with certain constraints like a minimal distance for, e.g., the delay\_seconds parameter) and, using these settings, five different guitar samples were taken from the target and reference guitar. The used parameter settings are given in Table \ref{tab:effect_parameters}.  The reference dry signal $y_{dry}$ was processed by the respective ground truth effect. These signals were then processed by the ResNets in the different conditions to extract effect embeddings which were subsequently used to condition the TCN generator. This TCN generator then processed the  dry input signals $x_{dry}$.
All other test conditions without conditioning also processed the dry input signals $x_{dry}$.
In total, 15 samples per guitar effect, each of a duration of 4 s, were used resulting in an overall of 45 samples, and thus 45 ratings for each condition per subject. All stimuli were loudness-normalized before playing them back to the subjects. 
The presentation order of the stimuli as well as of the  three effect classes was chosen randomly (i.e. random with-in class and between-class without mixing effects) for each subject.

\section{\uppercase{Results}}
Waveforms for the static TCN generator, the FiLM conditioned generator and the hyper-conditioned generator 
for one Feedback Delay sample presented in the listening test is shown in Fig. \ref{fig:example_waveform}. 
The error is considerably higher for the FiLM conditioned generator compared to the hyper-conditioned one. The error of the static TCN generator is very close to zero for this sample. Additional examples for Reverb and Distortion are given on the article's homepage\footnote{ https://02vhokm4.github.io/BlindGuitarEffectCloning/}.

\subsection{\uppercase{Objective Evaluation}}
Table \ref{tab:obj_eval_t} presents the results of the objective evaluation. The results are separated in in-distribution and out-of-distribution results. in-distribution results were computed on the validation split of the dataset and as such measure model performance on unseen samples of guitars and recording setups seen during the training.
out-of-distribution results were computed solely on the two new guitars recorded for the listening test as well as additional recordings by a third guitar played by the first author. That is, this measures the generalization capability to entirely unseen guitars and recording setups. In most cases the hyper-network conditioned model matches or surpasses the performance of the FiLM conditioned network.
This is true for all three guitar effects, where the FiLM conditioned network can only match the hyper-conditioned network for the Distortion effect. In particular, the parameter regression error indicates a better acoustic match of the hyper-conditioned network. 
There is only a tiny difference in the objective evaluation between the in-distribution and the out-of-distribution performance suggesting good generalization.

\subsection{\uppercase{Listening Test}}
The results of the listening test can be only briefly summarized due to page constraints. Table \ref{tab:mushra_ci} shows bootstrapped 95\,\% confidence intervals for the mean rating based on the subjects' ratings using 10,000 repetitions. Only for Feedback Delay a significant difference between the \textbf{FILM} and \textbf{HYPER} condition was observed ($p<0.05$ Tukey-HSD). The \textbf{HYPER} condition achieved a MUSHRA score of 90.3 across all conditions compared to 87.5 for the \textbf{FILM} condition albeit this difference is not statistical significant ($p > 0.05$). The \textbf{REF} condition achieved a MUSHRA score of 92.4 across all effects potentially suggesting a slight difference to the \textbf{HYPER} condition although this difference was not significant ($p > 0.05$). The \textbf{FILM} condition achieved slightly better ratings for Reverb and Distortion than the \textbf{HYPER}, however, the differences are not significant ($p > 0.05$).
While the mean MUSHRA rating of the \textbf{REF} conditiong was slightly better than the mean MUSHRA rating of \textbf{STATIC} condition, this difference was not significant ($p> 0.05$). 

\begin{table*}
  \centering
  \small
  \caption{Objective evaluation for the static TCN generator as well  as FiLM and hyper-conditioned test conditions of the listening test. The evaluation considered in-distribution samples and out-of-distribution samples. The former was assessed on the validation split, the latter on samples recorded from three (by the models) unseen  guitars. The MUSHRA columns show model performances on the subset of the MUSHRA samples  of all out-of-distribution samples. Best values between hyper- and FiLM-conditioning in bold font, underlined the absolute best.}
  \label{tab:obj_eval_t}

  \begin{subtable}{\textwidth}
    \centering
    \caption{Delay}
    \label{tab:obj_delay_t}
    \begin{tabular*}{\textwidth}{@{\extracolsep{\fill}}lccccccccc}
      \toprule
       & \multicolumn{3}{c}{In-distribution} & \multicolumn{6}{c}{Out-of-distribution} \\
      \cmidrule(lr){2-4} \cmidrule(lr){5-10}
       & & & & \multicolumn{3}{c}{All} & \multicolumn{3}{c}{MUSHRA} \\
      \cmidrule(lr){5-7} \cmidrule(lr){8-10}
      Metric & Static & FiLM & Hyper & Static & FiLM & Hyper & Static & FiLM & Hyper \\
      \midrule
      Acc.\,[\%] $\uparrow$ & 99.913 & 99.897 & \underline{\textbf{99.947}} & \underline{100.000} & 99.903 & \textbf{99.963} & \underline{100.000} & \underline{\textbf{100.000}} & \underline{\textbf{100.000}} \\
      CLAP $\downarrow$     & \underline{$<$0.0001} & 0.0034 & \textbf{0.0012} & \underline{$<$0.0001} & 0.0035 & \textbf{0.0012} & \underline{0.0004} & 0.0046 & \textbf{0.0012} \\
      FX-Enc. $\downarrow$  & \underline{0.0006} & 0.0477 & \textbf{0.0139} & \underline{0.0006} & 0.0508 & \textbf{0.0162} & \underline{0.0023} & 0.0735 & \textbf{0.0139} \\
      L1 $\downarrow$       & \underline{0.0002} & 0.0151 & \textbf{0.0041} & \underline{0.0002} & 0.0179 & \textbf{0.0050} & 0.0595 & 0.0157 & \underline{\textbf{0.0024}} \\
      MFCC $\downarrow$     & \underline{625} & 6597   & \textbf{1502} & \underline{152} & 7171   & \textbf{1854} & \underline{117} & 12179  & \textbf{1739} \\
      MSTFT $\downarrow$    & \underline{0.006} & 0.404  & \textbf{0.108} & \underline{0.006} & 0.458  & \textbf{0.129} & \underline{0.081} & 0.551  & \textbf{0.136} \\
      \midrule
      \multicolumn{10}{l}{\textit{Param. estm. error} $\downarrow$} \\
      \quad Delay time      & \underline{0.0005} & 0.0273 & \textbf{0.0011} & \underline{0.0001} & 0.0290 & \textbf{0.0009} & \underline{$<$0.0001} & 0.0743 & \underline{\textbf{$<$0.0001}} \\
      \quad Feedback        & \underline{0.0041} & 0.0878 & \textbf{0.0356} & \underline{0.0012} & 0.0899 & \textbf{0.0372} & \underline{0.0004} & 0.0731 & \textbf{0.0424} \\
      \quad Mix             & \underline{0.0006} & 0.0498 & \textbf{0.0167} & \underline{0.0002} & 0.0502 & \textbf{0.0194} & \underline{0.0001} & 0.0386 & \textbf{0.0113} \\
      \bottomrule
    \end{tabular*}
  \end{subtable}

  \vspace{1em}

  \begin{subtable}{\textwidth}
    \centering
    \caption{Distortion}
    \label{tab:obj_distortion_t}
    \begin{tabular*}{\textwidth}{@{\extracolsep{\fill}}lccccccccc}
      \toprule
       & \multicolumn{3}{c}{In-distribution} & \multicolumn{6}{c}{Out-of-distribution} \\
      \cmidrule(lr){2-4} \cmidrule(lr){5-10}
       & & & & \multicolumn{3}{c}{All} & \multicolumn{3}{c}{MUSHRA} \\
      \cmidrule(lr){5-7} \cmidrule(lr){8-10}
      Metric & Static & FiLM & Hyper & Static & FiLM & Hyper & Static & FiLM & Hyper \\
      \midrule
      Acc.\,[\%] $\uparrow$ & \underline{100.000} & 99.978 & \textbf{99.997} & \underline{100.000} & \textbf{99.866} & 99.841 & \underline{100.000} & \underline{\textbf{100.000}} & \underline{\textbf{100.000}} \\
      CLAP $\downarrow$     & \underline{0.0002} & 0.0020 & \textbf{0.0017} & \underline{$<$0.0001} & 0.0020 & \textbf{0.0019} & \underline{0.0001} & 0.0013 & \textbf{0.0012} \\
      FX-Enc. $\downarrow$  & \underline{0.0006} & 0.0358 & \textbf{0.0313} & \underline{0.0002} & 0.0398 & \textbf{0.0377} & \underline{0.0006} & \textbf{0.0242} & 0.0246 \\
      L1 $\downarrow$       & \underline{$<$0.0001} & 0.0232 & \textbf{0.0200} & \underline{$<$0.0001} & 0.0282 & \textbf{0.0262} & \underline{$<$0.0001} & \textbf{0.0187} & 0.0192 \\
      MFCC $\downarrow$     & \underline{12}  & 3218   & \textbf{2732} & \underline{13}  & 4009   & \textbf{3763} & \underline{30}  & \textbf{2603} & 3003   \\
      MSTFT $\downarrow$    & \underline{0.001} & 0.213  & \textbf{0.186} & \underline{0.001} & 0.267  & \textbf{0.248} & \underline{0.013} & \textbf{0.169} & 0.179  \\
      \midrule
      \multicolumn{10}{l}{\textit{Param. estm. error} $\downarrow$} \\
      \quad Drive [dB]      & \underline{0.008} & 1.085  & \textbf{0.972} & \underline{0.007} & 1.273  & \textbf{1.208} & \underline{0.004} & 0.841  & \textbf{0.803} \\
      \bottomrule
    \end{tabular*}
  \end{subtable}

  \vspace{1em}

  \begin{subtable}{\textwidth}
    \centering
    \caption{Reverb}
    \label{tab:obj_reverb_t}
    \begin{tabular*}{\textwidth}{@{\extracolsep{\fill}}lccccccccc}
      \toprule
       & \multicolumn{3}{c}{In-distribution} & \multicolumn{6}{c}{Out-of-distribution} \\
      \cmidrule(lr){2-4} \cmidrule(lr){5-10}
       & & & & \multicolumn{3}{c}{All} & \multicolumn{3}{c}{MUSHRA} \\
      \cmidrule(lr){5-7} \cmidrule(lr){8-10}
      Metric & Static & FiLM & Hyper & Static & FiLM & Hyper & Static & FiLM & Hyper \\
      \midrule
      Acc.\,[\%] $\uparrow$ & \underline{100.000} & 99.900 & \textbf{99.938} & \underline{100.000} & 99.909 & \textbf{99.991} & \underline{100.000} & \underline{\textbf{100.000}} & \underline{\textbf{100.000}} \\
      CLAP $\downarrow$     & 0.0018 & 0.0032 & \underline{\textbf{0.0016}} & 0.0021 & 0.0034 & \underline{\textbf{0.0016}} & \underline{0.0010} & 0.0039 & \textbf{0.0019} \\
      FX-Enc. $\downarrow$  & \underline{0.0142} & 0.0330 & \textbf{0.0155} & 0.0185 & 0.0363 & \underline{\textbf{0.0159}} & \underline{0.0092} & 0.0480 & \textbf{0.0216} \\
      L1 $\downarrow$       & \underline{0.0047} & 0.0127 & \textbf{0.0058} & \underline{0.0063} & 0.0146 & \underline{\textbf{0.0063}} & \underline{0.0023} & 0.0229 & \textbf{0.0084} \\
      MFCC $\downarrow$     & 1936   & 3689   & \underline{\textbf{1661}} & 2376   & 3861   & \underline{\textbf{1839}} & \underline{912} & 3861   & \textbf{1877} \\
      MSTFT $\downarrow$    & \underline{0.109} & 0.254  & \textbf{0.122} & 0.135  & 0.289  & \underline{\textbf{0.133}} & \underline{0.121} & 0.340  & \textbf{0.184} \\
      \midrule
      \multicolumn{10}{l}{\textit{Param. estm. error} $\downarrow$} \\
      \quad Damping         & \underline{0.0121} & 0.1953 & \textbf{0.0517} & \underline{0.0134} & 0.1988 & \textbf{0.0431} & \underline{0.0053} & 0.1273 & \textbf{0.0308} \\
      \quad Room size       & \underline{0.0086} & 0.0481 & \textbf{0.0302} & \underline{0.0087} & 0.0429 & \textbf{0.0265} & \underline{0.0061} & 0.0490 & \textbf{0.0195} \\
      \quad Wet level       & \underline{0.0057} & 0.0265 & \textbf{0.0203} & \underline{0.0062} & 0.0269 & \textbf{0.0196} & \underline{0.0033} & 0.0309 & \textbf{0.0164} \\
      \bottomrule
    \end{tabular*}
  \end{subtable}
\end{table*}

\begin{table*}
  \centering
  \setlength{\tabcolsep}{4pt}
  \setlength{\aboverulesep}{0pt}   
  \setlength{\belowrulesep}{0pt}
  \renewcommand{\arraystretch}{1.25}
  \caption{MUSHRA ratings: mean and bootstrapped 95\,\% confidence interval for all test conditions. }
  \label{tab:mushra_ci}
  \resizebox{\textwidth}{!}{%
  \scriptsize
  \begin{tabular}{l*{7}{|cc}}
    \toprule
     & \multicolumn{2}{c|}{Static} & \multicolumn{2}{c|}{FiLM} & \multicolumn{2}{c|}{Hyper} & \multicolumn{2}{c|}{Reference}
     & \multicolumn{2}{c|}{Static (undertr.)} & \multicolumn{2}{c|}{Altered param.} & \multicolumn{2}{c}{No effect} \\
    \cmidrule(lr){2-3} \cmidrule(lr){4-5} \cmidrule(lr){6-7} \cmidrule(lr){8-9}
    \cmidrule(lr){10-11} \cmidrule(lr){12-13} \cmidrule(lr){14-15}
    Effect      & Mean & CI           & Mean & CI           & Mean & CI           & Mean & CI           & Mean & CI           & Mean & CI           & Mean & CI           \\
    \midrule
    Delay       & 91.0 & [88.5, 93.3] & 80.4 & [76.6, 84.0] & 91.1 & [88.8, 93.3] & \textbf{91.9} & [89.5, 94.1] & 53.1 & [48.9, 57.3] & 28.7 & [25.5, 32.1] & 36.0 & [30.9, 41.1] \\
    Distortion  & \textbf{92.8} & [90.6, 94.8] & 90.4 & [87.8, 92.9] & 89.8 & [87.0, 92.3] & 91.8 & [89.6, 93.9] & 30.8 & [27.2, 34.4] & 40.0 & [36.5, 43.4] & 39.0 & [34.7, 43.3] \\
    Reverb      & 91.9 & [89.4, 94.1] & 91.7 & [89.2, 94.0] & 89.9 & [86.8, 92.6] & \textbf{93.5} & [91.1, 95.7] & 38.2 & [34.2, 42.3] & 57.4 & [53.2, 61.6] & 31.2 & [26.5, 36.2] \\
    \midrule
    All effects & 91.9 & [90.5, 93.2] & 87.5 & [85.8, 89.3] & 90.3 & [88.7, 91.7] & \textbf{92.4} & [91.1, 93.7] & 40.7 & [38.2, 43.2] & 42.0 & [39.7, 44.4] & 35.4 & [32.5, 38.2] \\
    \bottomrule
  \end{tabular}%
  }
\end{table*}

\section{\uppercase{Discussion}}
\label{sec:discussion}
This work investigated blind guitar effect cloning using hyper-networks. The proposed approach is pre-training free and end-to-end that is, no model parts are separately trained, the entire model is trained in one session.
The objective and subjective evaluations showed minor to zero differences between the reference condition and the hyper-network cloning approach, even for out-of-distribution samples as in the listening tests. Accordingly, for the case of single guitar recordings, the proposed approach achieves the goal of blind guitar effect cloning at least for certain effects.

Hyper-network conditioning proofed superior  according to the objective evaluation compared to FiLM conditioning, although in the listening test it achieved  a significantly higher MUSHRA rating only for the Feedback Delay with FiLM conditioning receiving slightly higher ratings for Reverb and Distortion (though not significant).  

FiLM conditioning appears to be substantially more limited regarding the possible manipulations of a model.
In contrast, hyper-network conditioning, where we generate the entire model's weights based on external signals, appears to be virtually unlimited in its expressive power, where the limitations only arise due to the limits of the expressive powers of neural networks in general.

Two restrictions were encountered during development, neither was due to the hyper-network which showed no obvious limitation in our work:

For one, the ResNet was unable to precisely extract the Feedback Delay's delay parameter setting based on log-Mel spectrograms, multi-resolution or not. A potential explanation could be the emphasis on more local features, as delayed repetitions have to be tracked across a longer time frame to reliably determine the Feedback Delay's parameter setting. An Audio Transformer \cite{AudioTransformer} was also evaluated for this task but did not surpass the ResNet. Only the augmentation of explicit autocorrelation information allowed the ResNet to estimate the delay parameter setting with minimal error.

A limitation of the particular generator we used in this work, the temporal convolutional network (TCN), was the inability to learn modulation effects like Phaser. Generators like Gated Convolutional Networks equipped with temporal FiLM (GCNTFs) \cite{GCNTF,Hinrichs24} can learn fixed-phase modulation effects but do not easily do so. Generating their weights, including the temporal FiLM, which uses a recurrent neural network, can quickly yield instabilities.

\subsection{\uppercase{Comparison to Other Work}}
\label{ssec:comparison_to_other_work}
The publications \cite{hyper-rnn,TAPE,Chen24,Chen24a}  are closely related to our work with in parts very similar approaches using the same ideas in slightly different ways and for different purposes:

The work closest to our own is \cite{Chen24a},  where tone embeddings are extracted from target audio signals to clone amplifier tone characteristics without dry reference. Unlike our work, Chen et al. use FiLM conditioning to achieve variation of the applied neural generator model's sound. They employ separate trainings for tone embedding encoder an the neural amplifier model, a gated convolutional network (GCN), and perform an objective evaluation based on complex STFTs. In particular, the tone embedding network and the generator are never jointly trained, possibly limiting the expressive power as the 
encoder is not explicitly encouraged to learn expressive encodings for different parameter settings by the training design.

In contrast to \cite{Chen24a}, who are researching amplifier emulation, we are concerned with cloning guitar effects and train end-to-end without any sort of pretraining. Additionally, we employed hyper-network conditioning which should be at least as powerful as FiLM conditioning and perform a more thorough objective evaluation and also performed a subjective evaluation comparing the two conditioning mechanisms. An important detail, a consequence of our end-to-end approach, is that the parameter settings of the guitar effects are naturally encoded in the effect embeddings generated by the ResNet.

In \cite{hyper-rnn}, a hyper-network is used to modify the weights of a recurrent neural network to clone the sound of two guitar effect pedals. However, going by the published code, no embedding network is used. Instead, ground truth parameter settings were stored and used as conditioning signal and passed to the hyper-network. This imposes a hard limit on the generalization of their approach.

In \cite{Chen24}, the general setup appears to be identical to this work with a tone embedding network (albeit of unknown architecture), a hyper-network and a neural effect generator (GCN). Their hyper-network generates delta weights that are added to the GCN weights where it remains unclear whether the GCN is pretrained in some way. The tone embedding network, referenced from their previous work, is again pretrained in a separate phase. No evaluation  of any kind is presented.

This again is in contrast with our approach, where everything is trained in a single phase, end-to-end, naturally capturing the impact of the parameter settings. Additionally, we focus on several guitar effects and present an in-depth objective and subjective evaluation.

Finally, and most recently, TAPE \cite{TAPE} was proposed which uses a gray-box approach to blind effect chain reconstruction. They employ a multi-phase training curriculum.
The authors employ a pretraining step for the effect embeddings, created by a Conformer, without consideration for the impact of the parameter settings (the authors call it "coarse label"), which are supposed to be deduced by their decoder.
Only in their final adversarial training-step, with a very small learning rate of $5e^{-6}$, are the individual model parts jointly trained.
This likely limits the consideration of the acoustic impact of the parameter settings as, e.g., leaving local minima is impeded at this point. In contrast, as we are training end-to-end in one phase, parameter settings have to be naturally differentiated by our ResNet embedding extractor.

\subsection{\uppercase{Limitations}}
The proposed approach currently assumes static guitar effects. Time-varying effects, where the parameter settings vary over time, are currently out of scope.
Finally, we only used one implementation per effect class such that different implementations of an effect class likely will not be cloned with high quality by the trained models. The approach also yields very good results with more effect implementations, however, due to page constraints no results can be shown.

\section{\uppercase{Conclusions}}
This work investigated blind cloning of guitar effects using hyper-networks. The proposed approach consists of an embedding extractor, the hyper-network and a neural effect generator. 
The proposed approach was compared with generator conditioning by feature-wise linear modulation (FiLM). The approach was objectively and subjectively evaluated. 
The objective evaluation indicated a superiority of hyper conditioning with parameter regression suggesting a good acoustic match with the target guitar effects. The subjective evaluation showed no significant difference for the hyper-cloned guitar effects compared to the reference effects with a mean rating of 92.4 for the ground-truth reference effect, 91.9 for a static neural generator, 90.3 for the hyper-conditioned and 87.5 for the FiLM-conditioned generator.



\section*{\uppercase{Acknowledgements}}
The authors would like to thank all subjects that participated in our study and Max Luttmann for supplying guitar recordings.

\begin{itemize}
    \item \textbf{Conflict of Interests}: The authors declare that they have no competing interests.

    \item \textbf{Financial and other support}: The research has not been funded by third parties.

 \item \textbf{Author Contribution}: RH and LJ declare equal contribution. 

\item \textbf{Data Sharing}:
The code is available upon request including a detailed description of the data generation and preprocessing steps.

\item \textbf{AI Tools}: LLMs were used as a search engine for coding-related issues but most software development work was performed manually or semi-manually, i.e., copy-and-paste plus adaptions. Latex tables  were generated using Claude Opus 5.5 based on results of human written code.
Fig. 2 was generated by Claude Opus 5.5 based on data provided by one of the main authors. The entire manuscript's text was written by the main authors.

\item \textbf{Author Contribution}: 
RH: Original idea, evaluation guidance, minor implementations (datasets and initial model tests), supervision, main author; 
LJ: Idea refinement, all major implementation work, statistical analysis, secondary author, MUSHRA implementation and supervision;  AL: Proof-reading, discussions; JÖ: Supervision, proof-reading.\\

\end{itemize}

\bibliographystyle{apalike}
\bibliography{example}

\end{document}